%% file: main.tex
\documentclass[
 reprint,
superscriptaddress,
 amsmath,amssymb,
 aps
]{revtex4-2}

\usepackage{graphicx}
\usepackage{multirow}
\usepackage{amsmath,amssymb,amsfonts}
\usepackage{amsthm}
\usepackage{mathrsfs}
\usepackage[title]{appendix}
\usepackage{xcolor}
\usepackage{textcomp}
\usepackage{booktabs}
\usepackage{algorithm}
\usepackage{algorithmicx}
\usepackage{algpseudocode}
\usepackage{listings}
\usepackage{etoolbox}
\usepackage{hyperref}
\usepackage{comment}

\newcommand{\id}{\mathbb{I}}
\newcommand{\sz}{\sigma_Z}
\newcommand{\dd}{\mathrm{d}}
\newcommand{\e}{\varepsilon}

\newcommand{\abs}[1]{\big|#1\big|}

\begin{document}

\preprint{APS/123-QED}

\title{Practical quantum secure direct communications using squeezed light}

\author{Nicholas Zaunders} 
\email{n.zaunders@uq.edu.au}
\affiliation{
    School of Mathematics and Physics, The University of Queensland, Brisbane, QLD 4072, Australia.
}

\author{Jiayi Qin} 
\email{jiayiqinphysics@gmail.com}
\thanks{N.Z. and J.Q. contributed equally to this work.}
\affiliation{
    Department of Quantum Science and Technology, Research School of Physics, The Australian National University, Canberra, ACT 2601, Australia.
}

\author{Angela Baiju}
\affiliation{
    Quantum Innovation Centre (Q.InC), Agency for Science Technology and Research (A*STAR), 2 Fusionopolis Way, Innovis \#08-03, Singapore 138634, Republic of Singapore.
}
\affiliation{
    Centre for Quantum Technologies (CQT), National University of Singapore, Singapore 117543, Republic of Singapore.
}

\author{Daniel Gould}
\affiliation{
    Department of Quantum Science and Technology, Research School of Physics, The Australian National University, Canberra, ACT 2601, Australia.
}

\author{Mar\'ia Garc\'ia Alonso}
\affiliation{
    Department of Quantum Science and Technology, Research School of Physics, The Australian National University, Canberra, ACT 2601, Australia.
}
\affiliation{
    Centro de F\'isica de Materiales, Paseo Manuel de Lardizabal, San Sebasti\'an, 20018, Gipuzkoa, Spain
}

\author{\"Ozlem Erk\i l\i \c{c}}
\affiliation{
    School of Mathematics and Physics, The University of Queensland, Brisbane, QLD 4072, Australia.
}
\affiliation{
    Department of Quantum Science and Technology, Research School of Physics, The Australian National University, Canberra, ACT 2601, Australia.
}

\author{Thomas Symul}
\affiliation{
Quintessence Labs, Unit 11, 18 Brindabella Circuit, Brindabella Business Park, Canberra Airport, Canberra, ACT 2609, Australia.
}

\author{Jie Zhao} 
\email{jie.zhao@anu.edu.au}
\affiliation{
    Department of Quantum Science and Technology, Research School of Physics, The Australian National University, Canberra, ACT 2601, Australia.
}

\author{Timothy C. Ralph}
\affiliation{
    School of Mathematics and Physics, The University of Queensland, Brisbane, QLD 4072, Australia.
}

\maketitle

\section*{Abstract}
Quantum cryptography is predominantly implemented through quantum key distribution, in which secure keys are first established and subsequently used to encrypt transmitted information. Direct quantum communication offers an alternative by securely communicating the information itself rather than cryptographic keys. However, existing implementations typically rely on complex architectures featuring two-way communication, eavesdropping detection or secrecy-capacity-based security. Here, we propose and demonstrate a direct quantum communication architecture based on physical-layer suppression of information leakage. By exploiting the zero-information-leakage properties of squeezed states transmitted over passive channels, we realise one-way secure communication without eavesdropping detection or secrecy-generation procedures. We experimentally verify the information-leakage-suppressed regime through direct characterisation of an eavesdropper's accessible information and demonstrate secure communication across channel losses up to 27.1 dB, exceeding previous demonstrations at comparable losses while maintaining operation across a broad loss range. These results establish physical-layer suppression as a practical route towards low-latency, low-complexity and loss-tolerant quantum-secure communication.

\section*{Main section}
%% --- Introduction --- %%
Quantum cryptography promises information-theoretically secure communication over untrusted communication channels, allowing two parties to transmit information which remains inaccessible to an attacker even with unlimited quantum and classical resources~\cite{bennett_quantum_2014, ralph_continuous_1999}. The majority of research in quantum cryptography has focused on quantum key distribution (QKD)~\cite{pirandola_advances_2020}, which exploits quantum states to generate correlated measurements that can be distilled into a shared secret key through local operations and verified communication~\cite{leverrier_composable_2015}. However, secure quantum communication can also be achieved through quantum secure direct communication (QSDC) protocols~\cite{pan_evolution_2024}, where cryptographic keys are not required, and the message is instead transmitted directly to the desired party.%[background] 

Unlike key-establishment protocols, QSDC can, in principle, reduce the post-processing overhead associated with secure communication by avoiding the need for reconciliation, privacy amplification and long-term key management~\cite{long_theoretically_2002, deng_two-step_2003, deng_secure_2004, wang_quantum_2005, pirandola_quantum_2008, qi_implementation_2019, sun_toward_2020, pan_experimental_2020, cao_continuous-variable_2021, sheng_one-step_2022, zhang_realization_2022, liu_fiber-based_2022, cao_realization_2023, zhou_device-independent_2023, ahn_high-dimensional_2024}. However, this reduction in post-processing overhead has not translated into simple or efficient practical implementations. Existing QSDC protocols typically rely on sophisticated two-way communication, eavesdropping detection and secrecy-capacity-based security analysis techniques~\cite{pan_evolution_2024}. Consequently, achievable communication rates remain low~\cite{qi_implementation_2019, sheng_one-step_2022, zhang_realization_2022, wu_quantum_2022, liu_fiber-based_2022, cao_realization_2023, ahn_high-dimensional_2024}. Some implementations further require sophisticated resources, such as quantum memories~\cite{zhang_quantum_2017, sheng_one-step_2022, zhou_device-independent_2023, ahn_high-dimensional_2024}, limiting their potential for practical deployment.

In this work, we propose a direct quantum communication architecture that physically suppresses information leakage. Rather than relying on eavesdropping detection or secrecy-capacity-based security analysis, the security is established through Gaussian-modulated squeezed states that provide zero information leakage to a passive eavesdropper~\cite{jacobsen_complete_2018}. We then introduce a classical communication protocol that exploits the correlations retained by the legitimate parties to securely transmit direct messages. This architecture is particularly well suited to free-space optical links, where the passive-channel assumption can be enforced in practice~\cite{winnel_minimization_2021, hosseinidehaj_simple_2022, winnel_classical-quantum_2024}.

\begin{figure*}[ht!]
    \centering
    \includegraphics[width = 0.95\textwidth]{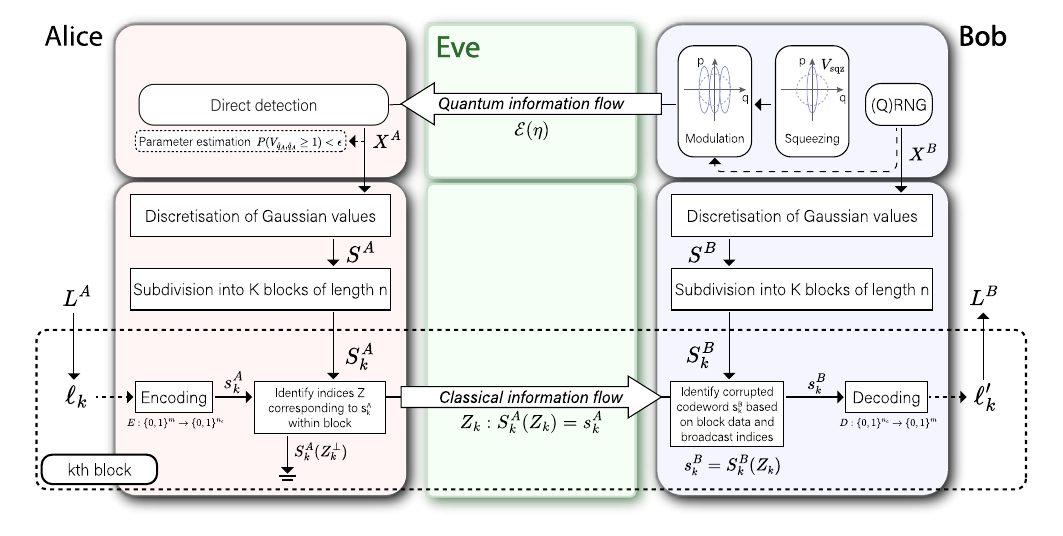}
    \caption{\textbf{Quantum secure direct communication protocol based on the zero-information-leakage channel.}
    The protocol is comprised of an initial quantum stage, where Alice measures Bob's signal to establish a measurement record which is correlated with Bob and uncorrelated with a passive attacker, and a secondary classical communication stage, where Alice uses the measurement outcomes to securely transmit a classical message to Bob. In the quantum stage, Bob prepares a single-mode squeezed state of variance $V_\mathrm{sqz}$ in the squeezing direction before and then modulates according to a zero-mean Gaussian distribution of variance $V_\mathrm{mod}$. The modulation variance is chosen such that the total variance of the modulated and squeezed quadrature is equivalent to vacuum, i.e. $V_{\rm sqz}+V_{\rm mod} = 1$. The mode is transmitted through a pure-loss channel of transmissivity $\eta$ to Alice, with Eve receiving the complementary channel output. After the quantum stage, Alice and Bob obtain the correlated Gaussian measurement records $X^A$ and $X^B$, while Eve's record {$X^E$} remains uncorrelated with Alice's. Alice can also partially verify the security of the channel by checking that the variance of her measurements is equivalent to vacuum. 
    In the communication stage, a discretisation and binning procedure maps the correlated Gaussian measurement records $X^{A,B,E}$ of each party to the correlated binary strings $S^{A,B,E}$ {respectively.} To communicate a binary message $L^A$ from Alice directly to Bob, the message is divided into blocks $\ell_k$, each of which is forward error-corrected to produce a codeword $s_k^A$. For each codeword, Alice identifies an index sequence $Z_k$ within the corresponding data block $S_k^A$ such that $S_k^A(Z_k)=s_k^A$, and broadcasts $Z_k$ to Bob via an authenticated classical public channel. Bob applies $Z_k$ to the corresponding data block $S_k^B$ to obtain the corresponding corrupted codeword $s_k^B = S_k^B(Z_k)$, which is error-corrected to recover the corresponding message block $\ell_k'$. This procedure is repeated for each message block to recover the complete message $L^B${. So long as the zero-information-leakage channel is maintained, the output $s_k^E = S_k^E(Z_k)$ obtained simultaneously by the attacker remains completely uncorrelated with the original codeword, and so Eve's equivalent decoded message $L^E$ yields no information.} {The length of the data blocks $S_k$ is chosen such that each block has enough occurrences of both binary values for index selection, with unselected bits discarded.} The effective rate of the protocol $R_\mathrm{eff} = m/n$ {is therefore given by the ratio of the message size $m$ to the data block size $n$ and} is upper-bounded by the rate of the chosen error-correction code. (Q)RNG: (quantum) random number generator.}
\label{fig:pubfig_flowchart}
\end{figure*}

We theoretically characterise and experimentally verify the zero information leakage through direct measurements of the information accessible to a passive eavesdropper. We implement a complete one-way communication workflow from correlated Gaussian measurements to secure message recovery, incorporating binary binning, encoding, decoding and forward error correction (FEC). The results demonstrate secure direct communication over passive channels with losses up to 27.1 dB while maintaining competitive communication performance across a broad operational loss range.

\bigskip
\noindent\textbf{Zero-information-leakage QSDC}. This protocol consists of two stages (Fig.~\ref{fig:pubfig_flowchart}): a quantum stage, in which a zero-information-leakage channel is established and correlated Gaussian measurements are distributed between the communicating parties, and a classical communication stage, in which the correlated Gaussian data is used to encode and transmit classical information in a way that is inaccessible to a passive eavesdropper. 

The objective of the quantum stage is to generate dual correlated classical registers between two communicating parties, Alice and Bob, while suppressing information leakage to a passive eavesdropper Eve. This is achieved by establishing an instance of the squeezed-state zero-information-leakage protocol proposed in \cite{jacobsen_complete_2018}. In this protocol, Bob first prepares a single-mode squeezed state, which is assumed to be pure, as shown in Fig.~\ref{fig:pubfig_flowchart}. We denote the amplitude and phase quadratures of the optical field by $\hat q$ and $\hat p$, respectively, and take $\hat q$ to be the squeezed quadrature. A modulation is subsequently applied to the squeezed quadrature in the form of a zero-mean Gaussian distribution of variance $V_{\rm mod}$. Denoting the variance of the squeezed quadrature before modulation by $V_{\rm sqz}$, the modulation is chosen such that the total variance in the modulated quadrature satisfies $V_{\rm sqz} + V_{\rm mod} = 1$, such that the variance of the modulated quadrature is indistinguishable from vacuum. Here we adopt the convention $\hbar = 2$. The prepared state is then transmitted to Alice {via the photon-loss channel $\mathcal{E}$ of transmissivity $\eta$}, who subsequently measures the modulated quadrature using direct \cite{bachor_guide_2019} or homodyne detection. {If the channel $\mathcal{E}$ is passive, i.e. where the optimal attack is equivalent to interference with an ancilla vacuum mode via a beamsplitter of transmissivity $\eta$, the squeezed and modulated quadrature is guaranteed to be uncorrelated with the attacker while remaining correlated between the two communicating parties.}

A full entanglement-based construction of the zero-information-leakage protocol and its correspondence with the prepare-and-measure parameters are given in the Supplementary Material. We parameterise the protocol according to the two-mode squeezing $r$ in the entanglement-based picture, equivalent to defining $V_{\rm sqz}=e^{-4r}$ in the prepare-and-measure basis. In the entanglement-based picture, the zero-information-leakage protocol is defined by the following relations on the relevant quadrature covariance elements:
\begin{align}
    V_{\hat q_A,\hat q_A} &= V_{\hat q_E,\hat q_E}=1,\\
    V_{\hat q_B,\hat q_A} &= \sqrt{\eta\,(2\sinh 2r)},\\
    V_{\hat q_A,\hat q_E} &= 0
\end{align}
where $V_{\hat q_X, \hat q_Y} = \langle \hat q_X \hat q_Y \rangle - \langle \hat q_X \rangle \langle \hat q_Y \rangle$ denotes the generalised quadrature covariance for the modes $X,Y~\in~\{A,B,E\}$ corresponding to Alice, Bob, and Eve. These relations show that Alice retains finite correlations with Bob while remaining uncorrelated with Eve. The resulting Gaussian mutual information between Alice and Bob, which upper-bounds the communication rate, is
\begin{align}
    I(B:A) &= -\frac{1}{2}
    \log_2\left[1-\eta(1-e^{-4r})\right].
    \label{eq:gaussian_mutual_information_ba}
\end{align}

We now proceed to the classical communication stage. To convert the mutual Gaussian data into a resource for classical communication, the continuous measurements must be discretised into an appropriate set of binary classical symbols. The simplest possible discretisation procedure is to convert each measurement outcome to a single bit via sign binning, i.e. assigning a binary 0 to positive outcomes and a binary 1 to negative outcomes. The resulting binary variables form an effective binary symmetric channel {$\mathcal{B}$ with a characteristic} bit-error rate $e_C$ defined via the joint quadrature probability distribution (Supplementary Material). The bit-error rate between Alice and Bob is given by
\begin{align}
    e_C(B:A) &= \frac{1}{\pi} \cos^{-1}\sqrt{\eta(1-e^{-4r})}.
    \label{eq:biterrorrate}
\end{align}
The corresponding binary-channel capacity is therefore
\begin{align}
    C_{\mathcal B} = 1-H(e_C),
    \label{eq:binary_channel_capacity}
\end{align}
where $H(\cdot)$ denotes the binary entropy function \cite{shannon_mathematical_1948}.

The correlated measurement records established in the quantum stage provide the resource required for direct communication (Fig.~\ref{fig:pubfig_flowchart}). After exchanging $N$ squeezed and modulated states and measuring the amplitude quadratures, Alice, Bob and Eve possess the Gaussian measurement ensembles, labelled $X^A$, $X^B$, $X^E \in \mathbb{R}^N$ respectively, where Bob and Alice share non-zero continuous mutual information but Alice and Eve remain completely uncorrelated. To partially verify that the zero-leakage condition is satisfied, Alice additionally performs a parameter estimation step on her received measurements to validate that the incoming mode is at the shot-noise level. Bob and Alice then discretize their Gaussian data to generate a pair of correlated bitstrings of length $N$, labelled $S^A$ and $S^B$ respectively. Because $I(B:A) \neq 0$, the classical information capacity $C_\mathcal{B}(B:A)$ between the two strings is also non-zero, and so Bob and Alice's shared measurements represent an exploitable classical communications resource.

Similarly, because Eve has no information about Alice's binary register, Alice can exploit this resource to perform secure direct communication over an authenticated public classical channel. Rather than transmitting the message itself, Alice communicates only the locations of appropriately correlated subsequences within her local register. Alice first subdivides $S^A$ into $K$ blocks of length $n$. Simultaneously, Alice subdivides the total classical message $L^A$ that she wishes to send into $K$ sub-words $\ell_k$ of length $m$, and generates a binary codeword $s_k^A$ of length $n_\mathrm{c} = m/R_\mathrm{FEC} \leq n$ using a forward error-correction code (FEC) of rate $R_\mathrm{FEC}$. She then identifies the string of indices $Z_k$ such that $S_k^A(Z_k) = s_k^A$ and publicly transmits $\{Z_k\}$ to Bob. All remaining bits in $S_k^A$ are discarded. 

Upon receiving the broadcast indices $Z_k$, Bob identifies the corresponding subsequence $s_k^B = S_k^B(Z_k)$, which is equivalent to Alice's codeword $s_k^A$ corrupted by transmission through the binary symmetric channel $\mathcal{B}$, where each bit has probability $e_C$ of flipping. He then corrects and decodes $s_k^B$ according to the error-correction scheme to recover the transmitted message sub-word $\ell_k'$ with logical error rate $e_C^{(L)}$. By Shannon's noisy channel coding theorem~\cite{shannon_mathematical_1948}, the total decoded message $L^B$ constructed from each $\ell_k'$ will be equivalent to Alice's message with arbitrary reliability given a sufficiently large code with rate below the channel capacity. From Alice and Bob's perspective, the protocol is completely equivalent to forward error corrected communication over the noisy binary symmetric channel $\mathcal{B}(e_C)$. The effective communication rate of the protocol is defined as $R_\mathrm{eff} = m/n$.

Since Eve has no correlations with Alice's register, the corresponding subsequence $s_k^E=S_k^E(Z_k)$ identified using the same broadcast indices and the decoded and corrected message $L^E$ remains uncorrelated with Alice's codeword. Consequently, Eve gains no information about the transmitted message.

\begin{figure}[t]
    \centering
\includegraphics[width = 1\columnwidth]{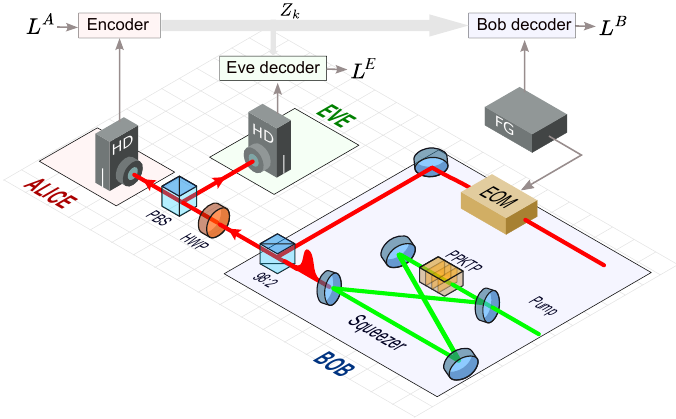}
    \caption{\textbf{Experimental schematic for the quantum secure direct communication protocol.} A squeezed vacuum field is generated by a PPKTP-based optical parametric squeezer and weakly interfered at a 98:2 beam splitter with a coherent field phase-modulated by an electro-optic modulator (EOM) driven with Gaussian noise from a function generator (FG). The resulting Gaussian-modulated squeezed state is transmitted through a variable passive channel implemented using a half-wave plate (HWP) and polarising beam splitter (PBS), with the two channel outputs measured by homodyne detectors (HDs) at Alice and Eve. The applied modulation provides Bob's local record. Alice encodes the message $L^A$ using her measurement record and broadcasts the resulting index sequence $Z$. Bob and Eve apply $Z$ to their respective records and perform the same decoding procedure, yielding $L^B$ and $L^E$, respectively. PPKTP, periodically poled potassium titanyl phosphate crystal.}
    \label{fig:pubfig_experiment}
\end{figure}

\bigskip
\noindent\textbf{Experimental Implementation.} The experimental implementation of the zero-information-leakage QSDC protocol is shown in Fig.~\ref{fig:pubfig_experiment}. Gaussian-modulated squeezed states were prepared by weakly interfering a squeezed vacuum field with a Gaussian-modulated coherent field on a 98:2 beam splitter. The squeezed vacuum was generated at 1550~nm using an optical parametric amplifier, while the coherent field was phase modulated by an electro-optic modulator driven with zero-mean Gaussian noise over a 0.5--5~MHz bandwidth. The relative phase between the two fields was actively stabilised such that the modulation was aligned with the squeezed quadrature, with the modulation strength adjusted to satisfy $V_{\rm sqz}+V_{\rm mod}=1$. The resulting state was transmitted through a variable passive-loss channel of transmissivity \(\eta\), implemented using a half-wave plate and polarising beam splitter. The quoted channel loss refers exclusively to this variable attenuation; other losses associated with state preparation, optical propagation and detection are instead reflected in the experimentally characterised squeezing and measured covariance statistics. The transmitted and reflected outputs were directed to Alice and Eve, respectively, and the modulated quadrature was measured simultaneously using independent balanced homodyne detectors.

A copy of the Gaussian modulation waveform applied to the electro-optic modulator was recorded simultaneously as Bob's reference record $X^B$, while the homodyne measurements at Alice and Eve provided the corresponding records $X^A$ and $X^E$. The three time-series records were temporally aligned and used to implement the communication protocol with two FEC schemes: a simple repetition code and a low-rate adaptive Raptor code. For the repetition-code analysis, each data set contained $N=40\times10^6$ samples and was digitally filtered over a 1.5--2.5~MHz analysis bandwidth. The Raptor-code implementation was performed separately using a wider 1.5--4.1~MHz analysis bandwidth, with its data requirements detailed in the Supplementary Material.

%% --- Rate of communication --- %%

\begin{figure}[!h]
    \centering
    \includegraphics[width = 1\columnwidth]{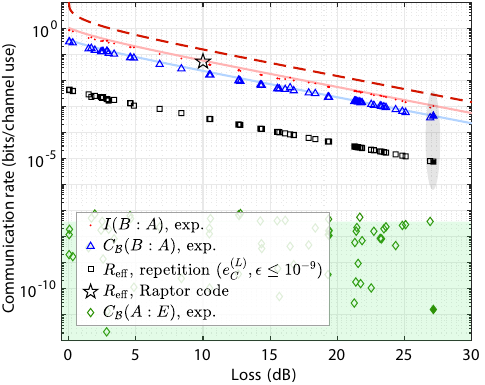}
    \caption{\textbf{Communication rates and information leakage of the direct communication protocol.} We compute the expected theoretical Gaussian mutual information $I(B:A)$ and binary-channel capacity $C_{\mathcal B}(B:A)$ between Bob and Alice for 6~dB single-mode squeezing. For each experimental data set, we infer the channel transmissivity $\eta$ and empirically compute the Gaussian mutual information and binary-channel capacity directly from the measured Gaussian records $X^A$ and $X^B$ and corresponding binary data $S^A$ and $S^B$ respectively. The effective communication rate $R_{\rm eff}$ is obtained using repetition-code implementation, with the code {size chosen such that \(e_C^{(L)}<10^{-9}\)} and the data {size chosen such that the probability of being unable to construct an arbitrary codeword is $\epsilon \leq 10^{-9}$}. The star shows the rate of the protocol for Raptor-code FEC at 10.0 dB (Methods). The highlighted data points indicate the 27.1-dB operating point used for the complete direct communication demonstration in Fig.~\ref{fig:pubfig_message}. The Alice--Eve binary-channel capacity $C_{\mathcal B}(A:E)$ is computed directly from $S^A$ and $S^E$ and remains below $\sim10^{-8}$ bits per channel use across the investigated loss range. Statistical uncertainties are smaller than the data markers over most of the measured range, while the green shaded region marks values up to the mean plus one standard deviation of all measured $C_{\mathcal{B}}(A:E)$ (Supplementary Section D). The red dashed line indicates the repeaterless bound \cite{pirandola_fundamental_2017}.}
    \label{fig:pubfig_communication_rate}
\end{figure}

\begin{figure*}[t]
    \centering
    \includegraphics[width = \textwidth]{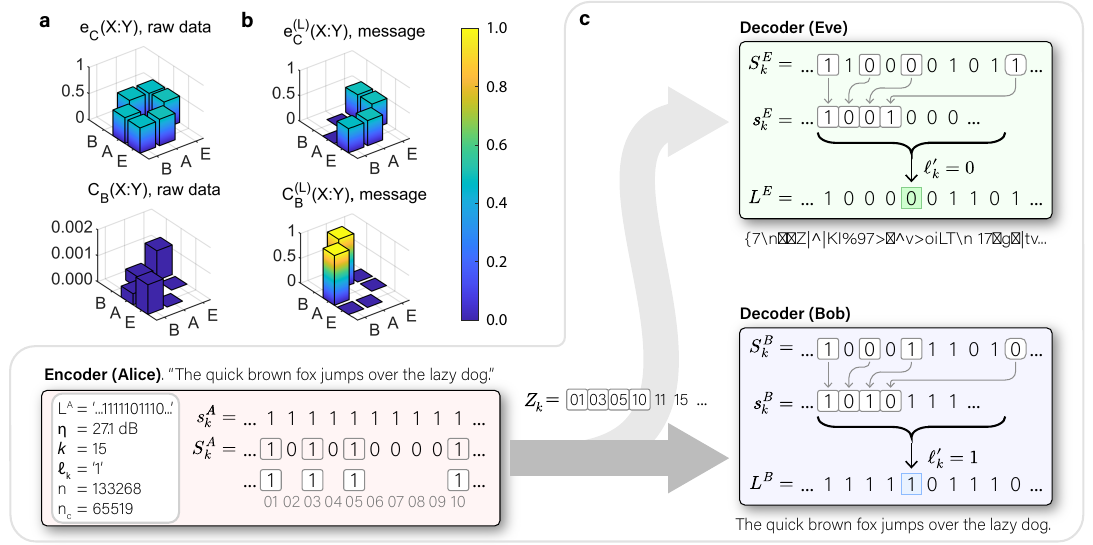}
    \caption{\textbf{Direct message transmission at 27.1 dB channel loss.} (a) Pairwise bit-error rates $e_C(X:Y)$ and binary-channel capacities $C_{\mathcal B}(X:Y)$ obtained from the digitised measurement records of Alice, Bob and Eve. (b) Corresponding logical error rates \(e_C^{(L)}(X:Y)\) and logical binary-channel capacities \(C_{\mathcal B}^{(L)}(X:Y)\) after message encoding and decoding. (c) Alice transmits the 308-bit test message ``\emph{The quick brown fox jumps over the lazy dog.}'' by encoding with respect to experimentally obtained measurement records. The encoding and decoding procedure is illustrated for the $k=15$ message block: Alice constructs the public index sequence $Z_k$ from her data block, while Bob and Eve apply the same indices to their respective records and independently decode the resulting codewords. Bob recovers the transmitted message without error, whereas Eve obtains an uncorrelated random sequence.}
\label{fig:pubfig_message}
\end{figure*}

\noindent\textbf{Rate of Communication.} Figure~\ref{fig:pubfig_communication_rate} summarises the communication performance of the protocol as a function of channel loss. The Gaussian mutual information provides an upper bound on the communication rate, while the binary-channel capacity gives the maximum rate available after sign-binning.  In the limit of high squeezing (\(r\gg1\)), the Gaussian mutual information approaches \(-\frac{1}{2}\log_2(1-\eta)\), corresponding to one-half of the repeaterless bound, \(-\log_2(1-\eta)\), for communication over a pure-loss channel~\cite{pirandola_fundamental_2017}. 

As shown in Fig.~\ref{fig:pubfig_communication_rate}, the experimentally measured Gaussian mutual information $I(B:A)$ and binary-channel capacity $C_{\mathcal B}(B:A)$ closely follow their respective theoretical predictions across the investigated loss range.

{The experimentally achievable effective rate, $R_\mathrm{eff}$, is further determined by the efficiency of the adopted FEC scheme. For the repetition code, the codeword length was determined from the measured Alice--Bob bit-error rate such that the logical error rate {$e_C^{(L)}$} after decoding satisfied $e_C^{(L)}<10^{-9}$. The data-block size $n$ was then chosen to accommodate the complete codeword of length $n_{\rm c}$ while constraining the probability $\epsilon$ of obtaining a block containing insufficient occurrences of either binary symbol to $\epsilon<10^{-9}$, a practical requirement which we refer to as the robustness condition. For the repetition encoding, each message block contains a single information bit ($m = 1$), yielding a codeword length $n_\mathrm{c} = 1/R_{\rm FEC}$. The robustness condition thus translates to a data-block size $n \gtrsim 2n_{\rm c}${,} since each data block must provide approximately $n_c$ occurrences of both binary symbols to allow Alice to generate either codeword from the data as required. Consequently, the effective communication rate becomes $R_{\rm eff} = m/n \simeq R_{\rm FEC}/2$. Further details of the repetition-code parameter selection and Raptor-code implementation are provided in the Supplementary Material. The effective communication rate $R_{\rm eff}$ obtained using repetition coding decreases with increasing channel loss, reflecting the increasing error-correction overhead as the Alice--Bob correlations weaken. In contrast, the measured Alice--Eve binary-channel capacity $C_{\mathcal B}(A:E)$ remains below $10^{-7}$ bits per channel use, corresponding to no more than 1 bit stolen per message or data block and demonstrating suppression of information leakage to a passive eavesdropper.} Using a low-rate, rate-adaptive Raptor code~[30] on a data set at 10.0~dB loss, we obtain an information rate of 0.052 bits per channel use (star in Fig.~3), $\approx 91\%$ of $I(B:A)$, with all $10^{7}$ message bits recovered without error (Methods).

We demonstrate the complete communication protocol at the highest investigated channel loss of 27.1~dB (Fig.~\ref{fig:pubfig_message}), corresponding to the highlighted data points in Fig.~\ref{fig:pubfig_communication_rate}. At this loss, the measured binary-channel capacity between Alice and Bob is $4.25\times10^{-4}$ bits per channel use, while the measured Alice--Eve binary-channel capacity at this operating point is below $10^{-10}$ bits per channel use. The corresponding pairwise bit-error rates and binary-channel capacities are shown in Fig.~\ref{fig:pubfig_message}a.

Based on the measured Alice--Bob bit-error rate, each message bit is encoded using a repetition code of length \(n_{\rm c}=65519\), chosen to suppress the logical error probability below \(10^{-9}\). The corresponding data-block size is \(n=133268\) such that the protocol achieves a robustness of $\epsilon \leq 10^{-9}$. These parameters yield an effective communication rate of \(R_{\rm eff}=7.5\times10^{-6}\) bits per channel use. After error correction, the Alice--Bob logical error rate is reduced to zero, while the Alice--Eve logical error rate remains close to 0.5 (Fig.~\ref{fig:pubfig_message}b).

Fig.~\ref{fig:pubfig_message}c explicitly illustrates the operation of the classical communication stage based on the 27.1 dB data set. The protocol is executed for the 308-bit test message ``The quick brown fox jumps over the lazy dog.'' For each message bit, Alice constructs the corresponding codeword and public index sequence $Z_k$ and broadcasts them to Bob and Eve. Each party then extracts the corrupted codeword by applying $Z_k$ to their respective data blocks before decoding. Bob recovers the complete message without error, whereas Eve obtains an uncorrelated random sequence, providing a direct operational demonstration of reliable communication with suppressed information leakage to a passive eavesdropper. Numerical simulations further indicate that a postselection strategy can improve the achievable communication rate by up to 20\%, as detailed in the Supplementary Material.

%% --- Discussion --- %%

\begin{figure}[!t]
    \centering
    \includegraphics[width = 1\columnwidth]{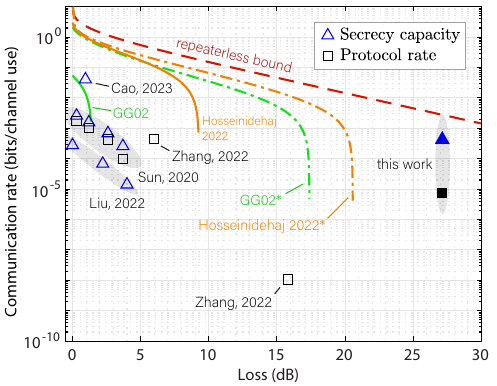}
    \caption{\textbf{Comparison with state-of-the-art quantum-secure communication protocols.}
    Open triangles and squares show the secrecy capacities and experimentally-achieved communication rates, respectively, reported for existing QSDC protocols, while the filled markers in the highlighted region show the corresponding results from this work. The red dashed line denotes the repeaterless bound for a pure-loss channel. For comparison, finite-size secret-key rates for the indicated QKD protocols are evaluated under the experimental conditions of the present work ($N=40\times10^6$ samples and 6.2~dB squeezing; solid lines) and for $N=10^{10}$ samples with the squeezing optimised over $r$ (dot-dashed lines).}
\label{fig:pubfig_keyrates_comparison}
\end{figure}

\medskip
\noindent\textbf{Discussion.} The protocol introduced here offers substantially improved communication rate and loss tolerance compared with representative existing QSDC schemes~\cite{pan_evolution_2024}. As shown in Fig.~\ref{fig:pubfig_keyrates_comparison}, the protocol achieves higher communication rates than comparable protocols~\cite{sun_toward_2020, liu_fiber-based_2022, zhang_realization_2022, cao_continuous-variable_2021}, particularly in the high-loss regime. To our knowledge, this demonstration of passive-channel secure direct communication at 27.1~dB of channel loss exceeds the previous experimental state-of-the-art at 15.8 dB loss~\cite{zhang_realization_2022}, and note that as a proof-of-principle demonstration, this maximum investigated loss is set only by the accessible splitting ratio of the variable-loss channel, rather than by any fundamental limitation of the protocol. Furthermore, with a low-rate Raptor code the protocol reaches $\approx 91\%$ of the Gaussian channel capacity at 10.0~dB, showing that much higher rates are accessible with modern FEC.

Not only does the protocol offer improved performance and loss tolerance, it also substantially simplifies both the operation and implementation of QSDC. The all-Gaussian architecture avoids the need for single-photon preparation or detection~\cite{long_theoretically_2002, deng_two-step_2003, deng_secure_2004, wang_quantum_2005, zhang_quantum_2017, qi_implementation_2019, sun_toward_2020, pan_experimental_2020, sheng_one-step_2022, zhang_realization_2022, liu_fiber-based_2022, zhou_device-independent_2023, ahn_high-dimensional_2024}, generation of entangled sources~\cite{long_theoretically_2002, deng_two-step_2003, wang_quantum_2005, zhang_quantum_2017, sheng_one-step_2022} or quantum memories~\cite{zhang_quantum_2017, sheng_one-step_2022, zhou_device-independent_2023, ahn_high-dimensional_2024}, each of which features commonly in contemporary QSDC protocols. The zero-information-leakage property also removes the dependence on secrecy estimation procedures commonly utilised in QSDC security analyses~\cite{wu_security_2019, qi_implementation_2019, sun_toward_2020, pan_experimental_2020, cao_continuous-variable_2021, zhou_device-independent_2020, zhang_realization_2022, wu_quantum_2022, liu_fiber-based_2022, zhou_device-independent_2023, ahn_high-dimensional_2024}. Furthermore, a key strength of the protocol is that it avoids the need for two-way classical or quantum communication~\cite{long_theoretically_2002, deng_two-step_2003, deng_secure_2004, wang_quantum_2005, pirandola_quantum_2008, qi_implementation_2019, sun_toward_2020, pan_experimental_2020, cao_continuous-variable_2021, sheng_one-step_2022, zhang_realization_2022, liu_fiber-based_2022, cao_realization_2023, zhou_device-independent_2023, ahn_high-dimensional_2024}, which not only greatly simplifies the operation of the protocol but also helps to improve performance: because parameter estimation is performed locally and error correction is performed exclusively in the forward direction, the classical communication stage does not leak information via the side channels associated with e.g. two-way error correction or parameter estimation. In this way the scheme circumvents the need for privacy amplification entirely and consequently avoids the finite-size penalties associated with bounding the smooth min-entropy in equivalent two-way key-distillation protocols~\cite{leverrier_finite-size_2010,leverrier_composable_2015}.

As shown in Fig.~\ref{fig:pubfig_keyrates_comparison}, the resulting direct-message communication rates also exceed the finite-size secret-key rates obtained for equivalent CV-QKD protocols~\cite{grosshans_continuous_2002, hosseinidehaj_simple_2022} evaluated under the same sample size, squeezing and passive-channel assumption. The simplicity of the Gaussian source and modulation as well as the classical encoding process also enables both high repetition rates and low communication latency. These features, together with the high rates of communication achieved, highlight the practical utility of the scheme.

More broadly, the protocol addresses several of the challenges currently faced by existing QSDC protocols, including the need for one-way quantum communication, favourable loss scaling, practical error correction and compatibility with continuous-variable implementations~\cite{pan_evolution_2024}.

The current protocol relies on the assumption of a passive quantum channel. This operational context is particularly relevant to free-space implementations, where physical access to the propagation path can be constrained and active intervention may be detectable under appropriate channel-monitoring conditions~\cite{winnel_minimization_2021, hosseinidehaj_simple_2022, winnel_classical-quantum_2024}. This feature, combined with the inherent tolerance of the protocol to atmospheric noise \cite{winnel_classical-quantum_2024} and the minimal physical and technical requirements of the protocol, make the scheme especially amenable to satellite-based implementations; one might imagine a central satellite equipped with many squeezed sources transmitting to a network of ground-level receivers using local oscillator-free direct detection, who can then in turn broadcast information securely back to the satellite. We note that certain active attacks, for example intercept-resend strategies, could in principle be detected by randomly switching the measurement basis and testing the corresponding correlations in a similar manner to \cite{hillery_quantum_2000, cerf_quantum_2001}. However, establishing security against active attacks in the general case remains an open challenge.

Finally, while the security and operation of the protocol are largely independent of the choice of FEC used to perform the classical encoding and decoding, the choice of FEC does affect the applicability and versatility of the scheme. In this work, results are presented for both a simple repetition code and a more complex low-rate Raptor code. While the repetition code is highly inefficient, it provides a simple means of suppressing the logical error rate and is lightweight, fast and inherently rate-adaptive. In comparison, the Raptor code enables communication at rates much closer to the channel capacity but at the cost of increased computational complexity. In addition, operating at high ($> 90\%$) reconciliation efficiencies would require two-way classical communication to be implemented, since frames that fail the decoding on the initial round require Bob to request and then receive further parity bits from Alice. This represents additional communication overhead, though the net number of channel uses may still be less than repetition codes depending on the characteristics of the channel. Depending on whether low latency, simplicity and cost are more valuable than raw efficiency in any given implementation, it may therefore be more favourable to avoid more complex modern FEC codes in favour of the less efficient repetition encoding.

\medskip
\textbf{Conclusion.} In this work, we report a protocol for end-to-end Gaussian secure direct communication using continuous-variable squeezed states. The protocol builds on the zero-information-leakage properties of Gaussian-modulated squeezed states transmitted through passive channels to establish measurement records that are correlated between the communicating parties while remaining uncorrelated with an
eavesdropper. This physical-layer security is combined with an error-corrected classical encoding scheme to perform secure and robust direct information transmission. We experimentally demonstrate the protocol over a broad range of channel losses and quantify the information available to a passive eavesdropper, and further implement a full end-to-end encoding and decoding of a classical message. We achieve an effective communication rate of $7.5\times10^{-6}$ bits per channel use at 27.1~dB of channel loss, with a logical error rate of less than $10^{-9}$ and fewer than 1 bit in $10^{10}$ divulged to an attacker. This represents, to our knowledge, the highest channel loss across which QSDC has been experimentally demonstrated.

Our scheme also improves communication rate and offers greater ease of implementation compared with existing QSDC demonstrations. It uses exclusively one-way classical and quantum communication and requires neither interactive classical information reconciliation nor quantum memories. Under the passive-channel zero-leakage condition, secrecy estimation and privacy amplification are also avoided. The protocol requires only a Gaussian squeezed-light source and modulation at the transmitter and is compatible with local-oscillator-free direct detection, offering the potential for simplified receiver architectures. These properties are particularly useful for free-space optical communication, where simple receiver stations and one-way quantum transmission are advantageous. The protocol therefore provides a practical route towards free-space direct quantum communication, including potential satellite-based implementations.

%\bibliography{references}
\input{references}
\vfill
\pagebreak
~\\
\noindent \textbf{Acknowledgements:} 
\noindent \textbf{Funding:} The Australian Government supported this research through the Australian Research Council’s Linkage Projects funding scheme (Project No. LP200100601) and the Centre of Excellence for Quantum Computation and Communication Technology (Project No. CE170100012). J.Z. acknowledges support from the Australian Research Council (ARC) Discovery Early Career Research Award (DECRA), Grant No. DE260101046. The views expressed herein are those of the authors and are not necessarily those of the Australian Government or the Australian Research Council.\\

\noindent \textbf{Author Contributions} N.Z. and T.C.R. conceived and developed the theoretical framework. J.Q. and J.Z. conceived the experiment design. J.Q., A.B., D.G., M.G.A., O.E. and J.Z. planned and performed the experiment. J.Q., N.Z. and T.S. analysed the data. T.C.R. and J.Z. supervised the project. N.Z. and J.Q. wrote the manuscript. All authors discussed the results and contributed to the writing of the manuscript. N.Z. and J.Q. contributed equally to this work. \\

\noindent \textbf{Competing Interests} The authors declare that they have no competing financial interests.\\

\noindent \textbf{Data and materials availability:} Correspondence and requests for data and materials should be addressed to N.Z., J.Q. and J.Z.

\clearpage

\section*{Methods}

\textbf{Experimental details.}
All optical fields were derived from a continuous-wave fibre laser operating at 1550~nm (NKT Photonics Koheras ADJUSTIK seed laser, amplified by a Koheras BOOSTIK fibre amplifier). Squeezed vacuum was generated using a below-threshold bow-tie optical parametric amplifier containing a periodically poled potassium titanyl phosphate crystal. The 775~nm pump was produced by second-harmonic generation of the fundamental laser in a separate bow-tie cavity. The squeezed-light source, including the cavity geometry, coherent-control scheme and locking architecture, followed the design reported in Ref.~\cite{shajilal_126_2022}.

The local oscillators for Alice's and Eve's balanced homodyne detectors were derived from the same laser. Each homodyne phase was actively stabilised relative to the coherent locking field (CLF) to measure the squeezed quadrature. The modulation field was independently phase-locked to the CLF using the beat signal detected at the reflected port of the 98:2 beam splitter (see Fig.~2), ensuring that the modulation and homodyne measurements addressed the same quadrature. The electronic noise floor of each detector remained more than 20~dB below the shot-noise level within the measurement bandwidth. Unless otherwise stated, quadrature variances are expressed in shot-noise units.

\medskip
\textbf{Data Acquisition and Processing.}
A copy of the Gaussian modulation driving the EOM was recorded simultaneously and used as Bob's record $X^B$, while the homodyne measurements provided the corresponding Alice and Eve records $X^A$ and $X^E$. The three time-series records were temporally aligned by cross-correlation prior to further analysis.

The relative gain between Bob's electronic record and the optical quadrature measurements was calibrated using data collected at unit transmissivity ($\eta=1$). For two measured records $X$ and $Y$, we define their covariance as $V_{X,Y}=\langle(X-\langle X\rangle)(Y-\langle Y\rangle)\rangle$, such that $V_{X,X}$ denotes the variance of $X$. Defining $G$ as the effective gain relating Bob's record to the corresponding optical quadrature modulation, the Alice--Bob covariance at unit transmissivity is
\begin{equation}
    V_{X^A,X^B}=G V_{X^B,X^B},
\end{equation}
from which $G=V_{X^A,X^B}/V_{X^B,X^B}$ was obtained. The same calibrated gain was used for all subsequent channel settings. Since attenuation of the optical field by a channel of transmissivity $\eta$ reduces the correlated quadrature amplitude by $\sqrt{\eta}$, the measured Alice--Bob covariance satisfies
\begin{equation}
    V_{X^A,X^B}=\sqrt{\eta}\,G V_{X^B,X^B}.
\end{equation}
The transmissivity of each experimental channel setting was therefore determined directly from the measured covariance as $\eta=[V_{X^A,X^B}/(G V_{X^B,X^B})]^2$.

For the repetition-code analysis, the records were digitally filtered over a 1.5--2.5~MHz analysis bandwidth, with each experimental data set containing $N=40\times10^6$ samples. Covariance matrices were reconstructed from the aligned Gaussian records to quantify the correlations among Bob, Alice and Eve. The continuous records were then converted to bitstrings by one-bit sign discrimination, from which the pairwise bit-error rates and binary-channel capacities were calculated directly.

\medskip
\textbf{Raptor-code analysis.} The channel loss was set to 10.0~dB. Bob's modulation record and the homodyne outcomes at Alice's station were sampled at 20.8~MS/s. 155 records of $5\times10^6$ samples were experimentally acquired for a total of $7.75\times10^8$ samples. The 1.5--4.1~MHz sideband was extracted by band-pass filtering, IQ demodulating at 2.8 MHz to baseband, low-pass filtering below 1.3~MHz and down-sampling by a factor of 8, resulting in $1.25\times10^6$ Gaussian samples per record after concatenating the I and Q channels.

The resulting Gaussian-added white Gaussian noise (GAWGN) channel from Bob to Alice was then transformed into an effective binary added white Gaussian noise (Bi-AWGN) channel from Alice to Bob using the 8-dimensional reconciliation protocol \cite{Leverrier_2008}. Alice's binary data was derived from a quantum random number generator (QRNG), and her multi-dimensional syndrome was transmitted to Bob so that he could map his data to an effective Bi-AWGN channel. Alice then created two arrays of indices corresponding to the positions of her 0's and 1's respectively, which she then randomly shuffled using a QRNG generated seed. She used these indices to communicate with Bob in the same fashion as described in the main text.

Alice finally generated a message composed of $10^7$ random bits which she divided into message blocks of length 19936~bits to which she appended a 64-bit cyclic redundancy check (CRC) value. She then used a low-rate systematic Raptor encoder to encode the message blocks and associated CRC values into valid codewords, which she transmitted to Bob using the indices arrays previously generated.  As per the main text, Bob used these indices to generate a noisy version of Alice's codeword, which he then attempts to decode. This first encoding and decoding attempt was performed at a relatively high efficiency of 94\% of the channel capacity. When Bob was unable to decode a specific codeword, either due to the fact his decoder did not converge to a valid codeword, or its message block failed its CRC test, he requested extra parity bits from Alice, taking advantage of the rateless nature of the Raptor codes.

Using this approach, we found that Bob was able to successfully decode all $10^7$ message bits with a channel usage of $1.92\times10^8$ symbols, corresponding to an effective rate of 0.052 bits per channel use, to be compared to the estimated Gaussian channel capacity of the original channel of 0.0569.

\clearpage
\input{supplementary_materials_arxiv}
\end{document}

%% file: references.tex
%apsrev4-2.bst 2019-01-14 (MD) hand-edited version of apsrev4-1.bst
%Control: key (0)
%Control: author (8) initials jnrlst
%Control: editor formatted (1) identically to author
%Control: production of article title (0) allowed
%Control: page (0) single
%Control: year (1) truncated
%Control: production of eprint (0) enabled
%

%% file: supplementary_materials_arxiv.tex
\onecolumngrid

\section*{SUPPLEMENTARY MATERIAL}
\subsection{Characterising the zero-information-leakage channel}
\label{app:mutualinfo}

In this section we derive the properties of the protocol and describe the assumptions made in operation, based on the original proposal by Jacobsen et al. \cite{jacobsen_complete_2018}. We approach the information of the protocol from the entanglement-based perspective, which simplifies our calculations while being equivalent to the prepare-and-measure scheme. The purity of the squeezed state is assumed to be ideal for simplicity; the purity of the modulated signal is irrelevant because the antisqueezed quadrature is never used. Bob begins by preparing a Gaussian zero-mean EPR state $\hat \rho_{BA}$ of variance $V$, which is uniquely represented by the covariance matrix \cite{weedbrook_gaussian_2012}
\begin{align}
    V_{BA} &= \begin{pmatrix}
        V\id & \sqrt{V^2 - 1} \sz \\
        \sqrt{V^2 - 1} \sz & V\id 
    \end{pmatrix}.
\end{align}
To modulate the sent mode $A$ down to the shot-noise level, Bob applies a single-mode squeezing unitary $\hat U_1(r)$ to the outgoing beam, with symplectic representation $\hat S_1(r)$:
\begin{align}
    \hat S_1(r) &= \begin{pmatrix}
        1 & 0 & 0 & 0 \\
        0 & 1 & 0 & 0 \\
        0 & 0 & e^{-r} & 0 \\
        0 & 0 & 0 & e^{r}
    \end{pmatrix}
    \equiv  \begin{pmatrix}
        1 & 0 & 0 & 0 \\
        0 & 1 & 0 & 0 \\
        0 & 0 & \sqrt{V_r} & 0 \\
        0 & 0 & 0 & \frac{1}{\sqrt{V_r}}.
    \end{pmatrix}
\end{align}
The covariance matrix of the modulated state now becomes
\begin{align}
    V_{BA} &\longrightarrow \hat S_1(r) V_{BA} \hat S_1(r)^T = \begin{pmatrix}
        V & 0 & \sqrt{V_r(V^2 - 1)} & 0 \\
        0 & V & 0 & -\sqrt{\frac{(V^2 - 1)}{V_r}} \\
        \sqrt{V_r(V^2 - 1)} & 0 & VV_r & 0 \\
        0 & -\sqrt{\frac{(V^2 - 1)}{V_r}} & 0 & \frac{V}{V_r}.
    \end{pmatrix}
\end{align}
We relate this to the prepare-and-measure picture by equating the variances of the modulated mode such that $VV_r = V_{sqz} + V_{mod}$ and $V/V_r = 1/V_{sqz}$ \cite{jacobsen_complete_2018}. Bob now sends the squeezed and modulated mode to Alice via some thermal-loss channel $\mathcal{E}$ characterised by a transmission $\eta$ and thermal-noise contribution $\e$; we can represent this channel via its Stinespring dilation \cite{stinespring_positive_1955} as a third party Eve performing an entangling cloner attack on the state by mixing the outgoing mode $A$ with the mode $E_1$ of her own EPR state $\hat \rho_{E_1E_2}$, where again the state is represented by the covariance matrix
\begin{align}
    V_{E_1E_2} &= \begin{pmatrix}
        W\id & \sqrt{W^2 - 1} \sz \\
        \sqrt{W^2 - 1} \sz & W\id
    \end{pmatrix},
\end{align}
on a beamsplitter $\hat U_\mathrm{BS}(\eta)$ of transmissivity $\eta$ \cite{weedbrook_gaussian_2012}. Since the channel is Gaussian, the joint Gaussian state $\rho_{BAE_1E_2}$ held by Bob, Alice and Eve after the channel is completely represented by the covariance matrix
\begin{align}
    V_{BAE_1E_2} &= \hat S_{BS}(\eta) (V_{BA} \oplus V_{E_1E_2}) \hat S_{BS}(\eta )^T
\end{align}
for the joint covariance before the channel $V_{BA} \oplus V_{E_1E_2}$.

Since we are only interested in the amplitude quadrature $\hat q$, we compute the covariance matrix $V_{BAE_1E_2}^{(\hat q)}$ describing the covariance elements $V_{\hat q_{X}, \hat q_Y}$ between the amplitude quadrature of each pair of modes $X, Y \equiv \{B, A, E_1, E_2 \}$ in $\hat \rho_{BAE_1E_2}$:
\begin{align}
    V_{BAE_1E_2}^{(\hat q)} &= \begin{pmatrix}
        V                               & \sqrt{\eta  V_r (V^2-1)}          & \sqrt{(1-\eta )V_r(V^2 - 1)}      & 0 \\
        \sqrt{\eta  V_r (V^2-1)}        & \eta VV_r+(1-\eta) W              & -\sqrt{\eta (1-\eta)} (W-VV_r)    & -\sqrt{(1-\eta)(W^2 - 1)} \\
        \sqrt{(1-\eta )V_r(V^2 - 1)}    & -\sqrt{\eta (1-\eta )} (W-VV_r)   & (1-\eta ) V V_r+\eta  W           & \sqrt{\eta (W^2 - 1)} \\
        0                               & -\sqrt{(1-\eta )(W^2 - 1)}        & \sqrt{\eta (W^2 - 1)}             & W 
    \end{pmatrix} \label{eq:vABE_qmatrix_general}.
\end{align}
From Eq. \eqref{eq:vABE_qmatrix_general}, we can identify the correlation between the $\hat q$ quadrature of Eve's two modes with Alice's received mode.
\begin{align}
    V_{\hat q_A, \hat q_{E_1}} &= -\sqrt{\eta (1-\eta )}(W - VV_r) \label{eq:correlation_AE1}\\
    V_{\hat q_A, \hat q_{E_2}} &= -\sqrt{(1-\eta )(W^2 - 1)}. \label{eq:correlation_AE2}
\end{align}
In order for Alice to guarantee that Eve has no information on her measurements, she must ensure that both of these correlative terms vanish. Thus, from Eq.~\eqref{eq:correlation_AE2}, we require $W=1$, such that Eve's entangling-cloner attack is reduced to interaction with a vacuum mode. This is equivalent to assuming a pure-loss channel, for which passive attacks are optimal~\cite{navascues_optimality_2006, garcia-patron_unconditional_2006}. Under this assumption, Bob can then guarantee via Eq.~\eqref{eq:correlation_AE1} that Eve's correlation with Alice is zero, provided that he maintains $VV_r=1$, which he can do by correctly choosing his modulation.

We can use this property to prescribe a formal equivalence between the prepare-and-measure and entanglement-based pictures. Throughout the main text, $r$ denotes the squeezing parameter in the EB representation. Labelling the single-mode squeezing in the PM (EB) scheme as $r_\mathrm{PM}$ ($r_\mathrm{EB}$) and noting that the variance of the squeezed mode in the PM (EB) scheme is $V_\mathrm{sqz} = e^{-2r_\mathrm{PM}}$ ($V_r = e^{-2r_\mathrm{EB}}$), we find
    \begin{align}
        \frac{V}{V_r} = \frac{VV_r}{V_r^2} = \frac{1}{V_r^2} = \frac{1}{V_\mathrm{sqz}}
    \end{align}
and so $r_\mathrm{EB} = \frac{1}{2} r_\mathrm{PM}$, or alternatively twice as much squeezing is needed for the PM scheme to achieve the same correlations as in the EB picture.

Under these assumptions, the covariance matrix characterising the $\hat q$ quadrature distribution of the shared state $\rho_{BAE_1E_2}$ after the channel is given by
\begin{align}
    V_{BAE_1E_2}^{(\hat q)} &= \begin{pmatrix}
        V & \sqrt{\eta  V_r (V^2-1)} & \sqrt{(1-\eta )V_r(V^2 - 1)} & 0 \\
        \sqrt{\eta  V_r (V^2-1)} & 1 & 0 & 0 \\
        \sqrt{(1-\eta )V_r(V^2 - 1)} & 0 & 1 & 0 \\
        0 & 0 & 0 & 1 
    \end{pmatrix}
\intertext{or, simplifying by tracing out Eve's uncorrelated ancilla mode and setting $V_r = e^{-2r}$ and $V = e^{2r}$ for single-mode squeezing $r$,}
    V_{BAE_1}^{(\hat q)} &= \begin{pmatrix}
        e^{2r} & \sqrt{\eta } \sqrt{2\sinh(2r)} & \sqrt{(1-\eta )} \sqrt{2\sinh(2r)} \\
        \sqrt{\eta } \sqrt{2\sinh(2r)} & 1 & 0 \\
        \sqrt{(1-\eta )} \sqrt{2\sinh(2r)} & 0 & 1
    \end{pmatrix}. \label{eq:vBAE}
\end{align}
The Gaussian mutual information contained in the quadrature $\hat q$ between Bob and Alice, as well as Eve and Alice, can now be simply computed:
\begin{align}
    I(B:A) &= \frac{1}{2} \log_2 \left( \frac{V_B \cdot V_A}{\det[V_{BA}]} \right)
    = \frac{1}{2} \log_2 \left( \frac{e^{2r} \cdot 1}{e^{2r} - \eta \cdot 2\sinh 2r} \right)
    = -\frac{1}{2} \log_2 \left[ 1 - \eta (1 - e^{-4r}) \right] \\
    I(A:E) &= 0.
\end{align}

\subsection{Derivation of binary capacity}
The mutual information $I(B:A)$ represents the upper limit of communicable information between Alice and Bob \cite{shannon_mathematical_1948} with respect to their measurements of the encoded quadrature. In practical operation, however, approaching this upper bound is very difficult, since Gaussian alphabets are fundamentally continuous. Instead, it is common to digitise the infinite-dimensional Gaussian alphabet shared by Bob and Alice into a finite set of binary symbols via analog-to-digital conversion, trading off informational capacity for computational efficiency. In this protocol, we discretise the Gaussian data using one-bit sign binning, assigning \(0\) to measured values \(\geq0\) and \(1\) to measured values \(<0\). After digital binning, Alice and Bob replace their Gaussian measurement sets with correlations given by Eq. \eqref{eq:vBAE} with two mutually correlated bit strings characterised by some bit-error rate, which we will now calculate.

In the case of direct or homodyne detection, this bit-error rate $e_C$ is by definition equivalent to the probability that Alice measures $\hat q_A \leq 0$ while Bob simultaneously measures $\hat q_B \geq 0$ and vice versa. Thus
\begin{align}
    e_C &= \Xi(q_A < 0, q_B > 0) + \Xi(q_A > 0, q_B < 0).
\end{align}
Here $\Xi(q_A, q_B) \equiv \abs{\psi(q_A, q_B)}^2$ is the probability density function for the $\hat q$ quadratures of the Gaussian zero-mean joint quantum state $\hat \rho_{BA} = Tr_{E_1E_2}\left[\hat \rho_{BAE_1E_2} \right]$ shared by Bob and Alice after the state exchange stage of the protocol. $\hat  \rho_{BA}$ is fully characterised by the mean $\boldsymbol{\mu} = \boldsymbol{0}$ and covariance matrix
\begin{align}
    V_{BA} &= \begin{pmatrix}      
        e^{2 r} & 0 & \sqrt{\eta } \sqrt{2\sinh(2r)} & 0 \\
        0 & e^{2 r} & 0 & -e^{2r}\sqrt{\eta } \sqrt{2\sinh(2r)} \\
        \sqrt{\eta } \sqrt{2\sinh(2r)} & 0 & 1 & 0 \\
        0 & -e^{2r}\sqrt{\eta } \sqrt{2\sinh(2r)} & 0 & 1 - \eta (1 - e^{4 r}) \\
    \end{pmatrix}.
\end{align}
We can find $\Xi$ analytically via the marginals of the Wigner function $W_{BA}(\boldsymbol{x})$ corresponding to the state $\hat \rho_{BA}$:
\begin{align}
    W_{BA}(\boldsymbol{x}) &= \frac{\exp \left[-\frac{1}{2} (\boldsymbol{x} - \boldsymbol{\mu})^T V_{BA}^{-1} (\boldsymbol{x} - \boldsymbol{\mu}) \right] }{(2\pi)^2 \sqrt{\det V_{BA}}} \\
    \Xi(q_A, q_B) &= \iint \dd p_A \dd p_B \ W_{BA}(q_A, p_A, q_B, p_B)
\end{align}
Computing $\Xi$, we obtain
\begin{align}
    \Xi(q_A, q_B) &= \frac{1}{2\pi}\frac{\exp \left[ -\frac{1}{2} \frac{e^{2r} \left( q_A^2 - 4 q_A q_B \sqrt{\eta \cosh r \sinh r} + e^{2r} q_B^2 - 2r[\eta + e^{4r}(1 - \eta)] \right)}{\eta + e^{4r}(1 - \eta)} \right]}{\sqrt{\eta + e^{4 r} (1 - \eta)}}
\end{align}
and so we find
\begin{align}
    \Xi(q_A < 0, q_B > 0) &= \int_{-\infty}^{0} \int_{0}^{\infty} \dd q_A \dd q_B \ \Xi(q_A, q_B) \\
    &= \frac{1}{2\pi}\cos^{-1} \sqrt{\eta (1-e^{-4 r})}.
\end{align}
Using the same approach for $\Xi(q_A > 0, q_B < 0)$, we obtain
\begin{align}
    e_C &= \frac{1}{\pi}\cos^{-1} \sqrt{\eta (1-e^{-4 r})}. \label{eq:data_biterrorrate}
\end{align}
The classical communication capacity $C_\mathcal{B}$ of the two correlated binary strings, i.e. the maximal amount of information shareable between Alice and Bob per bit, can be computed straightforwardly from the bit-error rate:
\begin{align}
    C_\mathcal{B} &= 1 - H(e_C) \\
    &= 1 + e_C \log_2(e_C) + (1 - e_C) \log_2(1 - e_C).
\end{align}

\subsection{Determining repetition code size and block size for a given error rate and robustness} \label{app:logicalBER_epsrobustness}
A key consideration in the practical implementation of the secure direct protocol is how Alice chooses the size $n$ of the block with which she transmits her messages $\ell_k$. The size of the block directly limits the size of the error-correcting code and consequently the achievable logical bit-error rate.

Furthermore, we also require that Alice discards the bits of each block not used in communicating a codeword. This is done so that the broadcast message $Z$ is guaranteed to be uncorrelated with Eve's measurements, and that Eve cannot gain an advantage by employing loopholes in the protocol that may arise from reusing block data. The consequence of this security requirement is that extra bits in each block may be required to guarantee we achieve the appropriate logical error rate depending on the type of error-correcting code used. We define these extra bits in terms of the `robustness', where we choose a block size $n$ larger than the codeword size $n_c=m/R_\mathrm{FEC}$ such that we have a probability $\leq \epsilon$ of obtaining a block without the correct properties required to encode our data to a given logical bit-error rate.

We describe here the logical bit-error rate and robustness requirements in the case of the repetition encoding, which is simple enough to allow for numerical formulae for $n$ and $R_\mathrm{FEC}$ to be given. Alice firstly selects her code size $1/R_\mathrm{FEC}$ such that for a given data error rate $e_C$, her logical error rate $e_C^{(L)}$ does not exceed some maximum threshold $\epsilon_\mathrm{BER}$, i.e. choosing the smallest odd integer $n_c = 1/R_\mathrm{FEC}$ such that
\begin{align}
    \sum_{j = \lceil n_c/2 \rceil}^{n_c} {n_c \choose j} (1 - e_C)^{n_c - j} e_C^{j} \leq \epsilon_\mathrm{BER}.
\end{align}
Secondly, because Alice must generate the repetition code from the random distribution within each block, she must also make sure $n$ is large enough such that she can be confident every block contains both enough binary $1$s and $0$s such that she can transmit a codeword of size at least $k$ while also discarding the remaining bits. To be $\epsilon$-confident that she will randomly obtain at least $n_c$ of each bit, she must choose her block size $n$ such that she satisfies
 \begin{align}
    P_{\text{Bin}[n,\frac{1}{2}]}(x < n_c) + P_{\text{Bin}[n,\frac{1}{2}]}(x > n - n_c) &\leq \epsilon.
\end{align}
Thus, the probability that a data block contains insufficient occurrences of either binary value to construct the required repetition codeword is at most \(\epsilon\). The integers $n$ and $n_c$ are computed numerically based on the inferred experimental bit-error rate of the binary Gaussian measurements, and in the main text we generally set $\epsilon_\mathrm{BER} = \epsilon = 10^{-9}$.

It is important to note that estimating the correct code size in this way requires Alice and Bob to estimate \(e_C\), and therefore requires prior channel characterisation if the channel loss \(\eta\) is unknown. However, we assume Alice has knowledge of the channel and so can estimate the correct code size based on the squeezing of her mode. This is not unreasonable, since Alice can, for example, send pilot pulses to estimate the channel characteristics prior to message transmission.

We note that the repetition code is an extremely inefficient choice ($n \gtrsim  2n_c$), since Alice is required to generate enough bits to compose a full codeword in both 1 and 0, and likely unreflective of the actual code used to transmit her information. In the limit of more complex codes with larger codewords, however, it is not unreasonable to assume that Alice would be likely to form the required codeword out of a given block with only a sub-linear amount of extra bits. This is because large, complex codewords are more likely to have a near-even distribution between both bits, and so it would be trivial to rearrange the bits of a block to encode any given codeword. In this limit we make the assumption $n \rightarrow n_c$.

\subsection{Estimating uncertainty of experimental measurements}
Statistical uncertainties in the experimentally measured Bob--Alice quantities were estimated using a block-bootstrap procedure applied to the filtered and temporally aligned measurement traces. Block resampling was used to account for temporal correlations in the processed time-series data rather than treating individual samples as statistically independent. For each experimental data set, the aligned traces were divided into contiguous blocks of 1000 samples and resampled with replacement to generate 200 bootstrap realisations. The channel efficiency $\eta$, Bob--Alice bit-error rate $e_C(B:A)$, and binary-channel capacity $C_{\mathcal B}(B:A)$ were recalculated for each realisation using the same analysis procedure as for the experimental data. The statistical uncertainty in each quantity was estimated as the standard deviation of the corresponding bootstrap distribution.

The resulting uncertainties are small across the investigated loss range and are generally smaller than the corresponding data markers in Fig.~3 of the main text. At the highest-loss operating point, the measured channel loss is $27.14\pm0.11$~dB, corresponding to $\eta=0.001934\pm0.000050$, while the Bob--Alice binary-channel capacity is $C_{\mathcal B}(B:A)=(4.25\pm0.12)\times10^{-4}$ bits per channel use. All quoted uncertainties correspond to one standard deviation obtained from the block-bootstrap analysis.

The Alice--Eve quantities require a different statistical interpretation. In the absence of Alice--Eve correlations, the measured bit-error rate $e_C(A:E)$ is expected to fluctuate about 0.5 because of the finite data size. Since deviations on either side of 0.5 map to positive values of the binary-channel capacity,
\begin{align}
    C_{\mathcal B}(A:E)
    =1-H_2\!\left[e_C(A:E)\right],
\end{align}
finite-sample fluctuations therefore produce a small positive apparent capacity even when the underlying Alice--Eve correlation is zero. Consequently, a conventional symmetric uncertainty on $C_{\mathcal B}(A:E)$ is not particularly informative in this regime. Instead, the green shaded region in Fig.~3 of the main text marks values up to the mean plus one standard deviation of all measured $C_{\mathcal{B}}(A:E)$ ($\approx4\times10^{-8}$ bits per channel use), indicating the scale of the apparent capacity arising from these fluctuations. For $N$ independent samples, $C_{\mathcal{B}}\approx(2/\ln2)\,[e_C(A:E)-1/2]^2$ with $\mathrm{Var}[e_C(A:E)]=1/(4N)$, so the expected apparent capacity is $1/(2N\ln2)\approx1.8\times10^{-8}$ bits per channel use for $N=4\times10^{7}$. The measured values have a mean of $1.9\times10^{-8}$ and a maximum of $7.7\times10^{-8}$ bits per channel use, consistent with zero Alice--Eve correlation.

\subsection{Enhanced performance via postselection.}
Compared to standard classical optical-frequency communication protocols, the effective signal-to-noise ratio of the squeezed-state protocol remains extremely low even for high squeezing and low loss. This is because resolving features at the sub-shot-noise level is naturally hard, and by construction, Bob cannot increase the separation of his sent states without jeopardising the security of the protocol. As a consequence the majority of his sent states tend to lie near the origin, where there is a roughly equal probability of obtaining a digital 0 or 1, regardless of the actual modulation.

\begin{figure}[h!]
    \centering
    \includegraphics{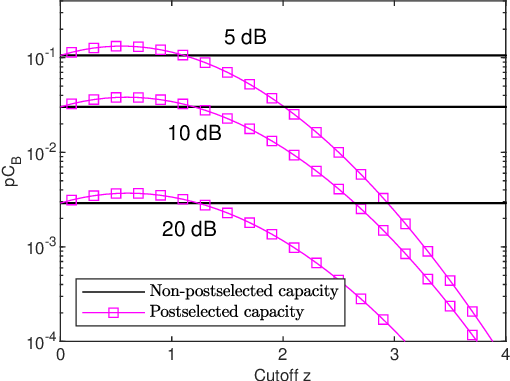}
    \caption{Trade-off curves for the postselected binary data, assuming Alice discards measurement results $X_i$ where $\abs{X_i} < z$. The effective binary channel capacity, $pC_\mathcal{B}$, between Alice and Bob's postselected registers is computed as a function of the cutoff limit $z$ for 5, 10 and 20 dB loss and a single-mode squeezing of 10 dB.}
    \label{fig:pubfig_postselection}
\end{figure}

To remedy this we propose a more sophisticated discretization process, wherein Alice postselects her data in such a way as to improve the distinguishability of her ensemble by discarding low-confidence measurement outcomes. She does this by instituting a cutoff $z$, discarding those measurements $X_i$ where $\abs{X_i} < z$, such that the fraction of kept states $p$ is given by
\begin{align}
   1 - p &= \int_{-\infty}^{\infty} \int_{-z}^{z} \dd q_A \dd q_B \ \Xi(q_A, q_B).
\end{align}
By only keeping measurements $\geq z$ or $\leq -z$, Alice ensures she only keeps those measurements which correspond to states with a high likelihood to be accurately distinguished by the discretization process. This produces a substantial increase in the relative correlations and subsequent decrease in the effective bit-error rate
\begin{align}
    e_C^{PS} &= P(q_A > z \ | \ q_B < 0) + P(q_A < -z \ | \ q_B > 0) \\
    &= \frac{1}{p} \bigg[ \int_{-\infty}^{0} \int_{z}^{\infty} \dd q_A \dd q_B \ \Xi(q_A, q_B) + \int_{0}^{\infty} \int_{-\infty}^{-z} \dd q_A \dd q_B \ \Xi(q_A, q_B) \bigg].
\end{align}
The cutoff therefore increases the postselected binary channel capacity $C_\mathcal{B}$ achievable by the protocol. However, Alice is necessarily required to obtain a factor $1/p$ more measurements to compensate for the data discarded during postselection, decreasing the effective rate. The capacity accounting for this trade-off, $pC_\mathcal{B}$ is computed theoretically in Fig. \ref{fig:pubfig_postselection} for a source of 10 dB squeezing.

The net result of postselection is that for values of the cutoff approximately within $z \in [0, 1.2]$, the net benefit gained by postselecting outweighs the extra data needed, leading to an overall gain in the binary mutual information. The maximal gain is approximately $20\%$, occurring at $z \simeq 0.6$, and is consistent across all levels of loss.

\subsection{Enhanced security via basis-switching}

In practice, Alice monitors the output of the channel in order to assess the security of the protocol. She does this by performing a parameter estimation step on the variance of her quadrature data: if the received data is not consistent to some confidence level $\epsilon_{PE}$ with a shot-noise input, the protocol is aborted, since this indicates that the signal has possibly been subject to an active attack by Eve. However, if instead Eve performs an intercept-resend attack by measuring Bob's incoming signal and separately resending the measured value onto Alice, Eve can gain correlations on both Alice and Bob's measurements without being detected.

To counter this, Bob can introduce a randomised basis-switching and basis-sifting element into the protocol similar to the basis-switching schemes described for early squeezed-state CV-QKD \cite{hillery_quantum_2000, cerf_quantum_2001}. For each shot, Bob chooses to modulate the information on a random quadrature, $\hat q$ or $\hat p$, and Alice subsequently measures a random quadrature via heterodyne detection. (The use of a heterodyne detection in the basis-switched protocol does also necessitate the use of a local oscillator between Alice and Bob, which can provide advantage to Eve in some circumstances via side-channel attacks, though we do not consider this here.) At the end of the protocol, Bob and Alice sift their bases via a trusted public channel. To perform an intercept-resend attack, Eve is now forced to measure and resend in a random basis per shot. With respect to the sifted measurement ensembles, Eve will choose the correct basis only 50\% of the time, and so the sub-ensemble Alice receives corresponding to these measurements will be at the shot-noise level. The other 50\% of the time, Eve chooses the incorrect basis, and so the variance of the state Alice receives is not sub-shot-noise but instead super-shot-noise in the measured quadrature. The total sifted ensemble is therefore above the shot-noise limit, which Alice can detect and identify, aborting the protocol. In exchange, the effective rate of the protocol is decreased by a factor $1/2$. It is worth emphasising that this does not defend against active attacks in general; it is difficult to prove security in the general case since the basis-switched protocol is no longer subject to Gaussian optimality.

\input{sup_references}